\documentclass[letterpaper,journal]{IEEEtran}
\usepackage{amsmath,amsfonts}
\usepackage{algorithmic}
\usepackage{algorithm}
\usepackage{array}
\usepackage{subcaption}
\usepackage{textcomp}
\usepackage{stfloats}
\usepackage{url}
\usepackage{verbatim}
\usepackage{graphicx}
\usepackage{cite}
\usepackage{booktabs}
\usepackage{multirow}
\usepackage{colortbl}
\usepackage[table]{xcolor}
\usepackage{hyperref}
\pdfmapfile{+ps2pk35.map}
\pdfmapfile{+uhv.map}
\pdfmapfile{+ucr.map}
\pdfmapfile{+cm.map}

\begin{document}

\title{The Road to Physical AI in Wireless Networks}

\author{Afan Ali,~\IEEEmembership{Senior Member,~IEEE}, Daniel Benevides da Costa,~\IEEEmembership{Senior Member,~IEEE}, and \\Ali Arshad Nasir,~\IEEEmembership{Senior Member,~IEEE}
\thanks{The authors are with the Interdisciplinary Research Center for Communication Systems and Sensing (IRC-CSS), Department of Electrical Engineering, King Fahd University of Petroleum and Minerals (KFUPM), Dhahran 31261, Saudi Arabia.}}

\markboth{}%
{Ali \MakeLowercase{\textit{et al.}}: The Road to Physical AI in Wireless Networks}

\maketitle

\begin{abstract}
Artificial intelligence (AI) has become integral to cellular networks as they evolve toward AI-native designs. Conventional AI learns one task from network data, and Generative AI adds broad network knowledge that adapts to new goals without retraining. Agentic AI builds on these models to reason about service goals, act on the network through tools, and adapt based on outcomes. All three, however, see only network measurements and react to a physical change after it affects service. This article traces the evolution toward Physical AI, which grounds network decisions in the real-world environment. We propose a framework that adds Physical AI as a closed-loop layer alongside Conventional and Agentic AI. In a dense urban case study with connected vehicles, it is shown that Agentic AI lowers service outage by fixing problems visible in network data, while Physical AI lowers it further by anticipating physical changes, using existing network procedures.
\end{abstract}

\section{Introduction}
\label{sec:I}

\IEEEPARstart{A}{s} cellular systems evolve toward the sixth generation (6G), wireless networks are expected to support communication, sensing, and computing within a shared infrastructure. The 3rd Generation Partnership Project (3GPP) identifies sensing and artificial intelligence (AI) among the capabilities needed for future services~\cite{3gpp38914}. Models trained on network measurements forecast traffic to guide radio sleep schedules for energy saving, and a commercial trial reported up to 33\% lower daily power consumption in fifth-generation (5G) radio units~\cite{vodafone2025}. Multi-agent reinforcement learning coordinates these decisions across cells~\cite{masrur2025sleep}, but policies learned from past measurements become less reliable when demand shifts unexpectedly.

Generative AI helps operators interpret such changes through large language models (LLMs) that read technical documentation, generate code, and formulate network models~\cite{zou2025telecomgpt}. Agentic AI, already deployed in live radio access networks (RANs)~\cite{dt2025guardian}, places an LLM inside a closed loop that pursues a service goal, calls tools, and evaluates the effect of configuration changes~\cite{xiao2025,elkael2026}. Physical AI extends this loop by combining network measurements with observations of the surrounding environment, which enables the network to anticipate changes in demand or coverage and adjust resources before service degrades.

\textbf{The Challenge:} The central challenge for AI in future wireless networks is knowing when a physical change, such as a truck that blocks a beam, requires action before service degrades. Network measurements show current service, while physical observations show where coverage or demand may change next, but these observations are often incomplete. Acting too early wastes resources, and waiting for network measurements to confirm a problem means that users already suffer poorer service. Physical AI addresses this challenge by combining both sources of evidence to anticipate service needs and by learning from the measured outcome of each action~\cite{wang2025,kumbhar2026}.

\textbf{Our Perspective:} Existing Physical AI designs work as separate systems and do not explain how they connect to the Conventional and Agentic AI that networks already run. We therefore propose a framework that adds Physical AI as a closed-loop layer alongside these paradigms. This layer combines reports from physical devices with network measurements to predict how the environment will affect each link, acts directly on fast changes, informs the agent on slower ones, and corrects itself from measured outcomes.

\section{The Evolution of AI in Wireless Networks}
\label{sec:II}
\begin{figure*}[t]
\centering
\fbox{\begin{minipage}{0.98\textwidth}
\centering
\includegraphics[width=0.95\textwidth,keepaspectratio]{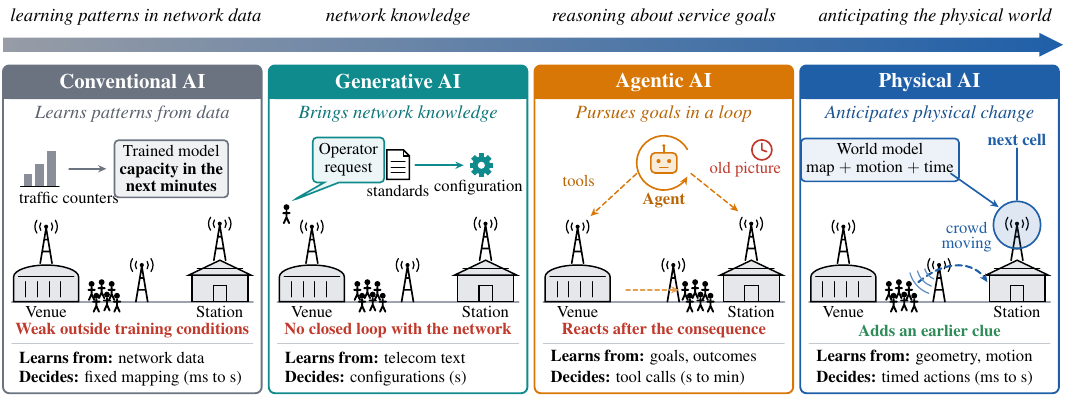}
\end{minipage}}
\caption{The evolution of AI in wireless networks, from learning patterns in network data, to reasoning about service goals, and to anticipating changes in the physical world.}
\label{fig:evolution}
\end{figure*}

In this section, we review the evolution of AI in cellular networks toward Physical AI, as illustrated in Fig.~\ref{fig:evolution}. Table~\ref{tab:capabilities} compares the four paradigms and shows that earlier ones detect a physical change only after it appears in network data.

\begin{table*}[!t]
\caption{Comparison of AI Paradigms in Wireless Networks.}
\label{tab:capabilities}
\centering
\definecolor{tconv}{HTML}{6B7280}\definecolor{tgen}{HTML}{0F8B8D}\definecolor{tagent}{HTML}{D97706}\definecolor{tphys}{HTML}{1F5FA8}
\definecolor{tmiss}{HTML}{C0392B}\definecolor{thead}{HTML}{1F2937}
\newcommand{\gencell}[3]{\cellcolor{#1}\color{white}\textbf{#2}\newline{\footnotesize #3}}
\newcommand{\hd}[1]{\color{white}\textbf{#1}}
\renewcommand{\arraystretch}{1.3}
\setlength{\aboverulesep}{0pt}\setlength{\belowrulesep}{0pt}
\begin{tabular}{>{\centering\arraybackslash}m{2.25cm}>{\raggedright\arraybackslash}m{2.7cm}>{\raggedright\arraybackslash}m{3.05cm}>{\centering\arraybackslash}m{1.3cm}>{\raggedright\arraybackslash}m{2.4cm}>{\raggedright\arraybackslash}m{3.4cm}}
\toprule
\rowcolor{thead}\hd{Paradigm} & \hd{Learns from} & \hd{Decides or produces} & \hd{Speed} & \hd{Adapts by} & \hd{Main limitation} \\
\gencell{tconv}{Conventional AI}{\cite{vodafone2025,masrur2025sleep}} &
 \cellcolor{tconv!10}Network measurements &
 \cellcolor{tconv!10}One trained task, such as when a radio unit sleeps &
 \cellcolor{tconv!10}ms to min &
 \cellcolor{tconv!10}Retraining on new data~\cite{elkael2026} &
 \cellcolor{tmiss!8}\color{tmiss!85!black}Weak when goals or conditions change~\cite{masrur2025sleep,elkael2026} \\
\gencell{tgen}{Generative AI}{\cite{zou2025telecomgpt,lin2025}} &
 \cellcolor{tgen!10}Standards, documents, and code &
 \cellcolor{tgen!10}Answers and code for new goals &
 \cellcolor{tgen!10}s &
 \cellcolor{tgen!10}Fine-tuning on network data &
 \cellcolor{tmiss!8}\color{tmiss!85!black}Does not act on the network, and is slow~\cite{lin2025} \\
\gencell{tagent}{Agentic AI}{\cite{xiao2025,elkael2026,dt2025guardian}} &
 \cellcolor{tagent!10}Operator goals and network measurements &
 \cellcolor{tagent!10}Power or resource settings through tools &
 \cellcolor{tagent!10}s to min &
 \cellcolor{tagent!10}Outcomes of its own actions &
 \cellcolor{tmiss!8}\color{tmiss!85!black}Adapts only after a failure~\cite{elkael2026} \\
\gencell{tphys}{Physical AI}{\cite{wang2025,kumbhar2026}} &
 \cellcolor{tphys!10}Positions and motion of physical bodies &
 \cellcolor{tphys!10}Handovers prepared before a blockage &
 \cellcolor{tphys!10}ms to s &
 \cellcolor{tphys!10}Measured outcomes, without retraining &
 \cellcolor{tmiss!8}\color{tmiss!85!black}Always-on monitoring, works apart from existing AI~\cite{wang2025,kumbhar2026} \\
\bottomrule
\end{tabular}
\end{table*}

\subsection{Conventional AI Models}

Conventional AI trains a model on past network data to perform one specific task, such as predicting traffic or selecting a beam. Typical AI models in wireless networks include convolutional neural networks (CNNs) for beam selection and channel estimation, long short-term memory (LSTM) networks for traffic forecasting, and deep reinforcement learning (DRL) for power control and resource allocation. In energy saving, for example, commercial trials already use such models to decide when a radio unit can sleep~\cite{vodafone2025}. These models are compact and fast, but their knowledge is fixed at training time. Approaches built on static traffic models fail to capture traffic that changes over time~\cite{masrur2025sleep}, and a new goal or a new environment usually requires retraining~\cite{elkael2026}. Overcoming this limit calls for broad knowledge of the network domain that can serve many tasks without retraining.

\subsection{Generative Models for Network Knowledge}

Unlike Conventional AI, which learns one task from task-specific data, Generative AI is trained on large and diverse data such as standards, technical documents, and code. It thus learns general network knowledge and applies it to a new task through a prompt rather than through retraining. A generative model can, for example, take a new goal stated in natural language, such as saving energy while keeping latency below a target, and suggest suitable settings. The authors in~\cite{zou2025telecomgpt} adapt a general LLM to wireless networks through fine-tuning on standards, code, and technical questions paired with correct answers. A single fine-tuned model then handles many tasks for which Conventional AI would need separate models.

\subsection{Agentic AI for Closed-Loop Operation}

A fine-tuned generative model may be trained on broad network data, but it responds only when prompted and its output is text. It does not observe the network, act on it, or adapt to the changing conditions. Agentic AI closes this gap by placing the model inside a continuous loop that perceives the network, decides, acts, and observes the outcome. The reasoning step often relies on an LLM, but it can also use optimization, rule-based planning, or a reinforcement learning policy. To act, the agent calls tools, which are software functions that let it read key performance indicators (KPIs), query traffic predictors, test actions on a digital twin of the network, and change configurations. The authors in~\cite{elkael2026} build such agents for the RAN, where each agent combines perception, memory of past decisions, reasoning with an LLM, and action on network parameters. They also show that an agent recovers from a drop in its prediction accuracy by retraining, but only after the failure, as it cannot anticipate a physical change before it appears in the data.

\subsection{Physical AI}

Physical AI has recently emerged as a paradigm that overcomes this limit by grounding network decisions in the physical environment. It predicts how the surroundings, the objects in them, and their motion will affect radio links, which allows the network to act before a change rather than after it. Physical AI systems rely on observations from the network itself, through integrated sensing and communication (ISAC)~\cite{strinati2025}, which reuses radio signals for sensing, and from the devices and vehicles that move through the environment.

\begin{figure*}[t]
\centering
\fbox{\includegraphics[width=\dimexpr0.8\textwidth-2\fboxsep-2\fboxrule\relax]{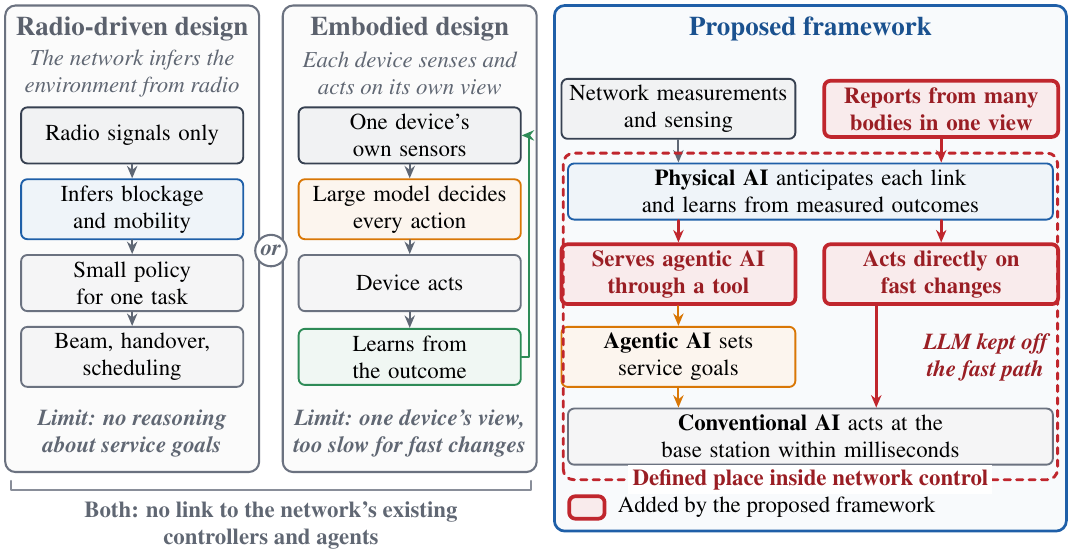}}
\caption{Existing Physical AI designs, radio-driven~\cite{kumbhar2026} and embodied~\cite{wang2025}, compared with the proposed framework.}
\label{fig:compare}
\end{figure*}

Recent works have made valuable progress toward this view, each from a different angle. The authors in~\cite{li2025handover} use physical information for mobility, as the base station tracks a vehicle's position through sensing and hands it over to the next cell based on where the vehicle is heading, rather than waiting for its signal to weaken. Such physical information often comes from several sensors, and the authors in~\cite{mishra2025} show that data from different sensors can be combined only if captured close enough in time to describe the same moment. Two works go further toward complete designs, which follow the two approaches compared in Fig.~\ref{fig:compare}. The authors in~\cite{kumbhar2026} follow a radio-driven approach, in which radio observations reveal blockage, user movement, and interference. In their case study, a logistic regression predicts the blockage risk from signal trends, and a backup beam is used once this risk crosses a threshold. The authors in~\cite{wang2025} instead follow an embodied approach, in which a vehicle fuses camera and Light Detection and Ranging (LiDAR) data through neural networks, decides with a multimodal LLM, acts, and learns by reflecting on each outcome. These designs, however, leave clear gaps, as the radio-driven design has no agent that reasons about service goals, while the embodied design relies on an LLM for every decision, which is too slow for fast physical changes and limits each device to its own view. Moreover, neither design explains how it connects to the Conventional and Agentic AI that networks already run, nor how it keeps learning once deployed~\cite{kumbhar2026}.

\subsection{Toward AI-Native Networks}

The 3GPP vision for future networks treats AI as a native capability, embedded throughout the network rather than kept as a separate add-on function~\cite{3gpp38914}. In our view, the path toward Physical AI should follow this vision and build on the Conventional, Generative, and Agentic AI that networks already run~\cite{dt2025guardian}, rather than replace it. Physical AI should join them as a new layer that grounds their decisions in physical constraints, which allows an AI-native network to anticipate physical changes rather than react to them.

\section{A Physical AI Framework for Future Wireless Networks}
\label{sec:III}

In this section, we propose a framework that adds Physical AI as a closed-loop layer working alongside Conventional and Agentic AI.

\begin{figure*}[t]
\centering
\fbox{\includegraphics[width=\dimexpr0.8\textwidth-2\fboxsep-2\fboxrule\relax]{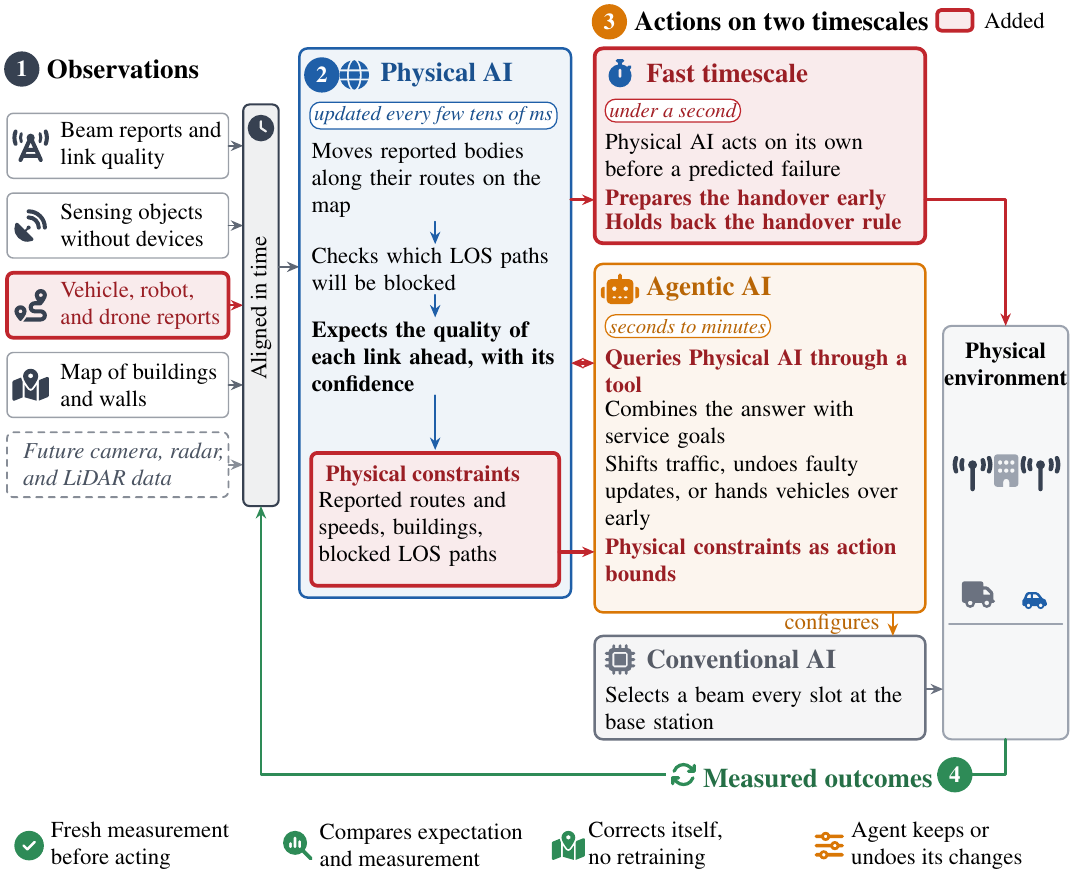}}
\caption{The proposed Physical AI framework in four steps, from observations to measured outcomes.}
\label{fig:architecture}
\end{figure*}

\subsection{Overview of the Proposed Physical AI Framework}

The right side of Fig.~\ref{fig:compare} shows the proposed framework, in which Physical AI runs as a closed loop inside network control, alongside the Conventional AI controllers at the base station and the Agentic AI that adjusts them to meet the operator's goals. The red blocks mark what the framework adds, and together they let the loop operate on two timescales, since physical changes do not all unfold at the same speed. On the slow timescale, from seconds to minutes, changes persist long enough for the agent to reason about them. Physical AI adds what the agent cannot see in the network data alone, namely whether a problem has a physical cause, which allows the agent to choose a fix that matches the cause rather than only the symptom. On the fast timescale, within a fraction of a second, changes such as a moving object that blocks a beam unfold faster than the agent can decide. Physical AI therefore acts on its own predictions and prevents such failures before they occur. Each change is handled at the speed at which it arises, which neither the radio-driven nor the embodied approach achieves on its own.

Handling each change at its own speed, however, requires knowledge that the network cannot infer from its own measurements, namely where each physical body is and where it is heading. This knowledge becomes essential in future wireless networks, which will rely on dense deployments of small cells at high frequencies, where narrow beams are easily blocked and a fast vehicle may cross several cells within a minute. Autonomous vehicles, robots, and drones already carry cameras, radar, LiDAR, and positioning, and many of them report part of this knowledge to the network~\cite{wang2025}. Such reports reveal not only where a body is but also where it intends to go, and as compact summaries they add little signaling overhead. As shown by the red block in Fig.~\ref{fig:compare}, Physical AI combines the reports of many bodies into one view of the area and treats them as physical constraints that every decision must respect. 

\subsection{From Observation to Outcome}

Fig.~\ref{fig:architecture} illustrates the four steps of the framework, which are explained as follows:

\textbf{(1) Observations:} At high frequencies such as millimeter-wave (mmWave) bands, a link depends strongly on the geometry around it. The direct line-of-sight (LOS) path carries most of the power, and a passing bus or truck can weaken it by 15 to 24~dB within a fraction of a second, leaving only weaker reflections from walls and vehicles. Predicting such changes requires knowing which paths exist and what may block them, which no single observation provides. Physical AI therefore combines four kinds of observations, most of which networks already collect. Beam reports show how strong each path is, while ISAC uses the base station's own signals as a radar to reveal objects that cannot report their position, such as a parked truck~\cite{strinati2025}. Vehicles, robots, and drones report their position and route, which shows where the LOS path will run next, and a map of buildings adds the surfaces that create reflections. As physical bodies share more sensor data in the future, new sources can join this set without changing the rest of the framework. Physical AI then aligns all observations in time, keeping only those captured close enough together to describe the same moment~\cite{mishra2025}.

\textbf{(2) Physical AI:} Every few tens of milliseconds, Physical AI uses the aligned observations to understand the area it covers and anticipate how each link will change. Unlike a single vehicle or drone that sees only its own surroundings, Physical AI combines the reports of all connected bodies with the digital map and with the objects revealed by sensing, which gives it one live picture of the whole area. This picture works as a continuously updated digital twin of the street, in which every reported body is moved forward along its route. Physical AI then looks a short time ahead and checks, for every vehicle, whether a moving body or an obstacle will cross the LOS path to its serving cell. If the path will be blocked, the vehicle should move to a neighboring cell whose path stays clear, and this handover can be prepared before the link fails. Each expectation also carries a level of confidence, which drops when a report is old or an object has not been reported, and the network acts only on confident expectations.

Throughout this step, Physical AI follows the rules of the physical world. Vehicles move only along the routes they report and at speeds they can reach, signals are strongly weakened by buildings, and a blocked LOS path cannot carry full power. The physical constraints and the expected state of each link are updated every few tens of milliseconds and passed to the actions of the next step.

\textbf{(3) Actions:} The expected state of each link from step~(2) then drives the actions of the framework on both of its timescales, and each expectation refers to the moment an action takes effect rather than the moment it is planned. On the fast timescale, Physical AI watches the next fraction of a second and acts on its own when the link of a vehicle to its serving cell is about to fail. It looks ahead by the time needed to prepare a handover, and two mechanisms make these timed actions effective. First, the target cell and beam are configured before the link fails, as in the conditional handover that 3GPP already defines~\cite{3gpp38331}, and the vehicle moves without a long interruption. Second, Physical AI holds back the standard handover rule while it expects the serving cell to stay usable, which avoids handing a vehicle to a briefly stronger neighbor and then back again.

On the slow timescale, the agent queries Physical AI through a tool and receives a summary of the next seconds to minutes, such as which cells will be blocked and which recent failures have a physical cause. The agent combines this summary with the operator's goals and adjusts the Conventional AI controllers. It can steer vehicles away from a cell affected by interference, roll back a faulty configuration, or hand vehicles over early where failures have a physical cause, such as a stationary obstacle. Physical AI also passes its physical constraints to the agent as action bounds and checks every action against them before execution. All these actions use existing parameters and procedures and need no new signaling.

\textbf{(4) Measured Outcomes:} Every action of step~(3) produces a measurement a moment later, and these measurements close the loop by returning to step~(1). On the fast timescale, a fresh measurement first confirms that a timed action still makes sense before it executes. Afterwards, Physical AI compares what it predicted with what was measured and corrects itself without retraining. The physics of radio propagation stays fixed, and only what Physical AI knows about the environment changes. A beam that keeps failing along one stretch of a street marks that stretch as blocked, for instance when a construction site appears before the map is updated. A gap between the predicted and the measured link quality on the same beam reveals interference, which Physical AI then includes in its predictions. On the slow timescale, the agent also checks the outcome of its own actions in the KPIs, and it keeps a change that helps and reverts one that does not. In this way, both Physical AI and the agent keep learning after deployment.

\subsection{Deployment Outlook}

We envision that, in an AI-native network, each part of the framework would run where its data arrives and where its timescale can be met. The Conventional AI controllers would remain at the base station, which would also execute every timed action from Physical AI, as a beam switch or a prepared handover must take effect within milliseconds. Physical AI would run at the network edge, where a single location covers all the cells of one area. There it could combine the reports from vehicles, robots, and drones with sensing from several cells and the digital map. The agent could also run at the edge, as it acts over seconds, which avoids the long response times of the cloud~\cite{lin2025}. The cloud would keep tasks that do not need fast responses, such as fine-tuning the agent's generative model and updating the digital map.

\section{Case Study of Connected Vehicles in a Dense Urban Cellular Network}
\label{sec:IV}

In this section, we evaluate the proposed framework in a dense urban cellular network that serves connected vehicles.

\begin{table}[t]
\caption{Case Study Settings.}
\label{tab:settings}
\centering
\definecolor{tconv}{HTML}{6B7280}\definecolor{tagent}{HTML}{D97706}\definecolor{tphys}{HTML}{1F5FA8}
\definecolor{thead}{HTML}{1F2937}\definecolor{tenv}{HTML}{0F8B8D}\definecolor{tevt}{HTML}{C0392B}
\newcommand{\grp}[2]{\multicolumn{2}{>{\columncolor{#1}}l}{\color{white}\textbf{#2}}\\}
\renewcommand{\arraystretch}{1.1}
\setlength{\aboverulesep}{0pt}\setlength{\belowrulesep}{0pt}
\footnotesize
\begin{tabular}{>{\raggedright\arraybackslash}p{1.85cm}>{\raggedright\arraybackslash}p{6.1cm}}
\toprule
\rowcolor{thead}\color{white}\textbf{Parameter} & \color{white}\textbf{Value} \\
\grp{tenv}{Scenario}
\rowcolor{tenv!10}Streets & Two crossing streets, 400~m long and 24~m wide, two lanes per direction, buildings at the corners \\
\rowcolor{tenv!10}Small cells & Four small base stations on lampposts at 6~m, one at each street end, each covering about 200~m of street up to the crossing \\
\rowcolor{tenv!10}Carrier & 28~GHz, 400~MHz bandwidth \\
\rowcolor{tenv!10}Transmit power & 29~dBm \\
\rowcolor{tenv!10}Antennas & Cell gain 24~dBi with 12$^\circ$ beamwidth, vehicle gain 12~dBi \\
\rowcolor{tenv!10}Noise figure & 10~dB \\
\rowcolor{tenv!10}Channel & 3GPP urban micro path loss and shadowing~\cite{3gpp38901}, SINR with interference from all cells \\
\rowcolor{tenv!10}Blockage loss & 15 to 24~dB by a bus or truck, added to the path loss \\
\rowcolor{tenv!10}Speeds & 36 and 47~km/h \\
\rowcolor{tenv!10}Traffic & 432 vehicles per hour per lane, buses and trucks 30\% in outer and 5\% in inner lanes \\
\rowcolor{tenv!10}Turns & 30\% turn right, 20\% turn left \\
\rowcolor{tenv!10}Required rate & 200~Mb/s per vehicle, rate from the Shannon formula, with bandwidth shared among the vehicles of a base station \\
\rowcolor{tenv!10}Duration & 40~min per run, 8 test runs \\
\grp{tevt}{Unexpected events}
\rowcolor{tevt!8}E1 at 10~min & Interferer at 30~dBm near cell~0 \\
\rowcolor{tevt!8}E2 at 20~min & Faulty update weakens the data beams of cell~1 by 8~dB \\
\rowcolor{tevt!8}E3 at 30~min & Construction truck parks at the side of a street \\
\grp{thead!80}{Handover procedure (same for all)}
\rowcolor{thead!6}Measurements & Every 150~ms, filtered \\
\rowcolor{thead!6}Preparation & 100~ms, command sent over the serving link~\cite{3gpp38331} \\
\rowcolor{thead!6}Link failure & Below $-8$~dB SINR for 1~s, then 0.5~s to reconnect \\
\grp{tconv}{Conventional AI}
\rowcolor{tconv!10}Model & LSTM with 32, 64, and 32 units \\
\rowcolor{tconv!10}Inputs & RSRP, RSRQ, and SINR of 4 cells over 1.5~s \\
\rowcolor{tconv!10}Training & Offline, on 4 runs of 20~min without events, threshold set on 3 runs \\
\grp{tagent}{Agentic AI (Conventional AI plus agent)}
\rowcolor{tagent!10}LLM & Qwen2.5-1.5B-Instruct, fine-tuned with LoRA \\
\rowcolor{tagent!10}Training & 20 runs of 40~min with random events (18 training, 2 validation) \\
\rowcolor{tagent!10}Checklist & Roll back if a cell degrades right after a configuration change, raise power under interference (up to +6~dB), then steer away, hand over early in a new failure spot, keep an action only if outage drops by 5\%, otherwise do nothing \\
\rowcolor{tagent!10}Actions & Raise power in 3~dB steps (up to +6~dB), steer away, roll back, early handover in a failure spot, revert \\
\rowcolor{tagent!10}Timing & Checks every 5~s, 2~s from decision to effect \\
\grp{tphys}{Physical AI (Agentic AI plus physical constraints and control links)}
\rowcolor{tphys!10}Reports & Vehicle routes, positions of 80\% of buses and trucks \\
\rowcolor{tphys!10}Sensing & ISAC senses large vehicles and obstacles within 150~m \\
\rowcolor{tphys!10}Interferer & Located from what several cells measure \\
\rowcolor{tphys!10}What-if & Expected outage of each action before it is applied \\
\rowcolor{tphys!10}Checklist & Same steps as Agentic AI, except that it takes the action with the lowest expected outage in the what-if check and skips failure spots that Physical AI already explains \\
\rowcolor{tphys!10}Prediction & Every link up to 1.5~s ahead, updated every 50~ms \\
\bottomrule
\end{tabular}
\end{table}

\subsection{Scenario and Controllers}

\textbf{Scenario:} We consider a crossing of two city streets with buildings at the corners, with the settings in Table~\ref{tab:settings}. Four small cells on lampposts sit at the ends of both streets, face the crossing, and operate at 28~GHz with a 400~MHz bandwidth. Each link follows the 3GPP urban micro path loss with shadowing, without small-scale fading, and its SINR includes interference from all other cells. Cars, buses, and trucks pass through the crossing at city speeds, and some turn at the corner. We set the required rate to 200~Mb/s per vehicle, as future connected vehicles will share camera, radar, and LiDAR data with maps and video. By the Shannon formula, a clear beam above 15~dB SINR carries over 2~Gb/s in 400~MHz, which allows a cell to serve several vehicles at this rate. Two everyday effects threaten these links, as a vehicle turning at the corner loses its LOS path to the old cell, and a passing bus or truck can block nearby cars for a second or more.

\begin{figure*}[t]
\centering
\fbox{\begin{minipage}{\dimexpr0.97\textwidth-2\fboxsep-2\fboxrule\relax}
\centering
\includegraphics[width=0.49\linewidth]{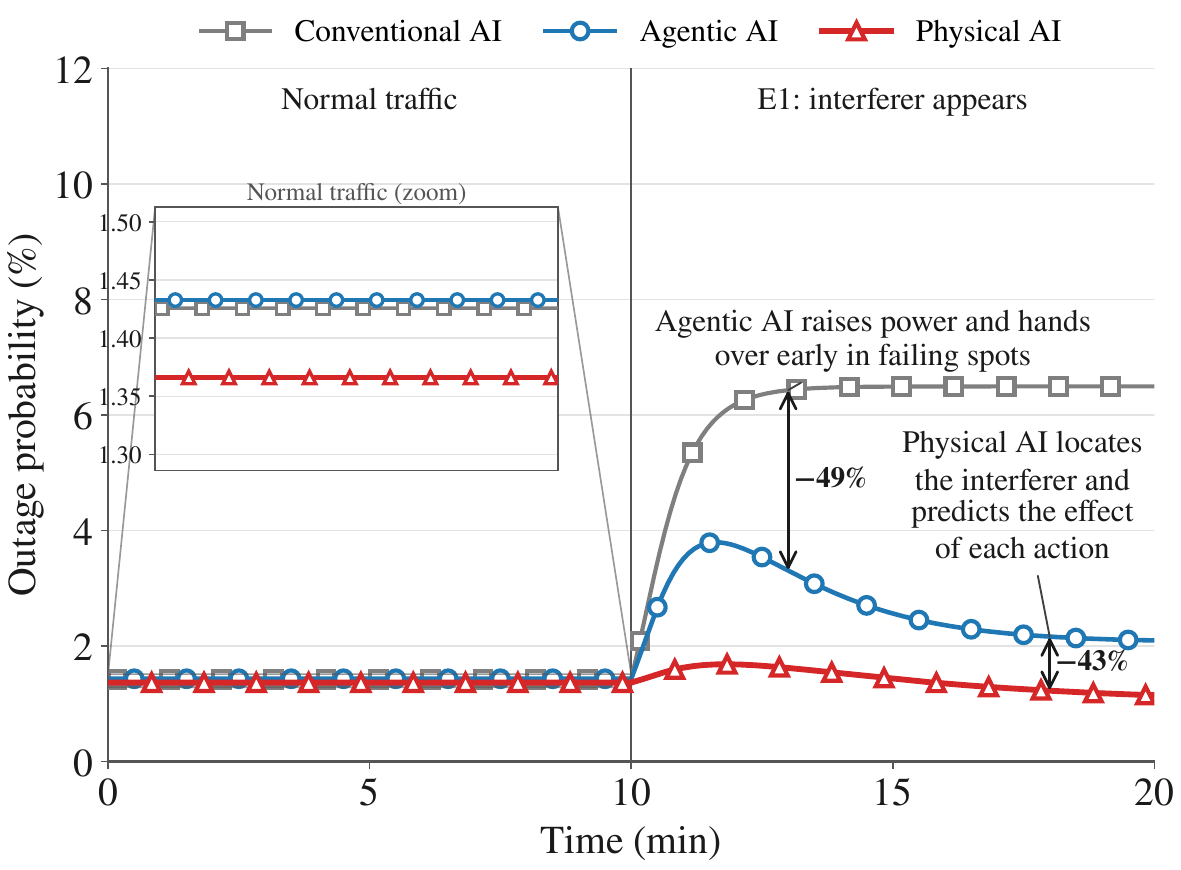}\hfill
\includegraphics[width=0.49\linewidth]{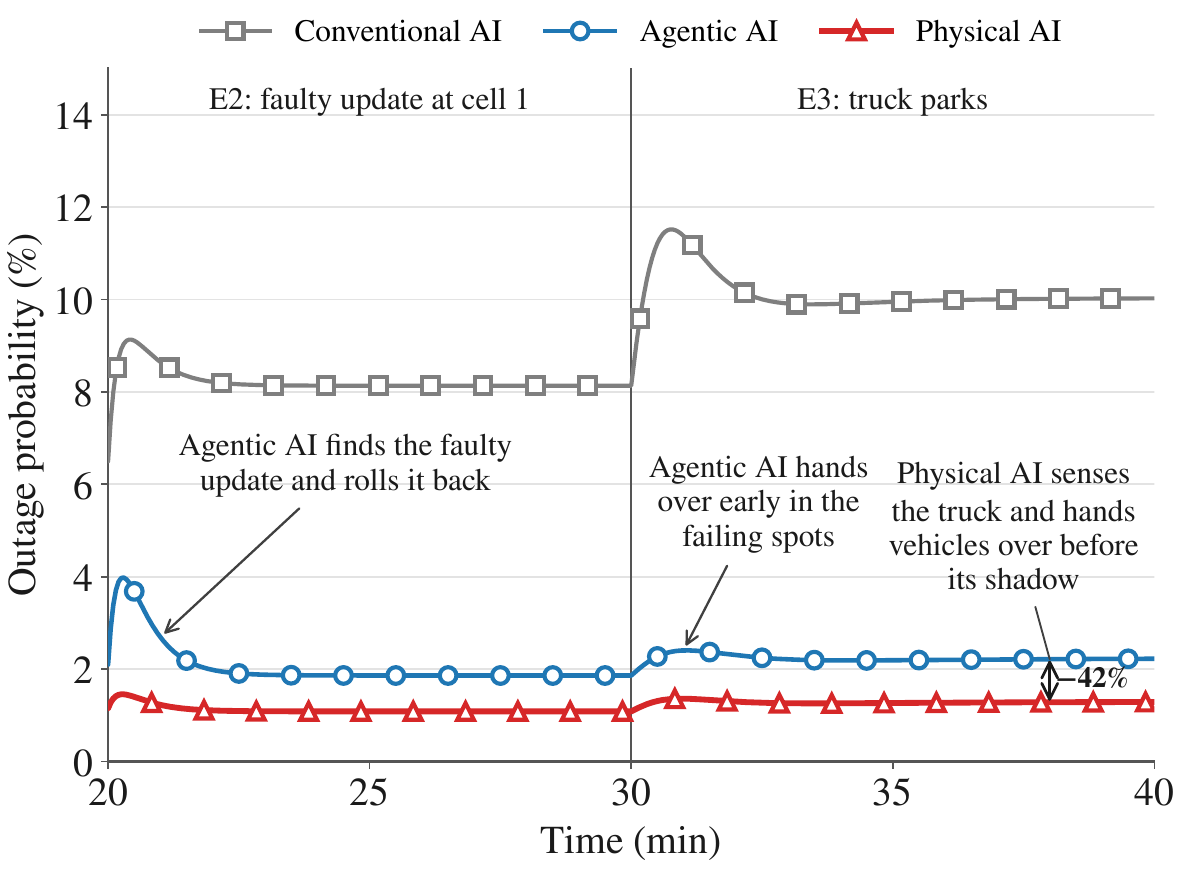}
\end{minipage}}

\vspace{2pt}
\begin{minipage}{\dimexpr0.97\textwidth-2\fboxsep-2\fboxrule\relax}
\begin{subfigure}[t]{0.49\linewidth}
\centering
\caption{Normal traffic, followed by E1 (interferer).}
\label{fig:outage_a}
\end{subfigure}\hfill
\begin{subfigure}[t]{0.49\linewidth}
\centering
\caption{E2 (faulty update at cell~1), followed by E3 (parked truck).}
\label{fig:outage_b}
\end{subfigure}
\end{minipage}
\caption{Outage probability over time for the three AI paradigms, averaged over 8 test runs.}
\label{fig:outage}
\end{figure*}

\textbf{Three Unexpected Events:} As real networks rarely stay as planned, we add three unexpected events on top of this daily traffic, one every 10 minutes. Each event is a slow change from Section~\ref{sec:III}, and each is visible to a different kind of observation. At 10 minutes, an unplanned transmitter near cell~0 starts to interfere with its links (E1). At 20 minutes, a faulty software update, not a physical change, weakens the data beams of cell~1 (E2). Vehicle reports still look normal, and only the record of recent configuration changes reveals the cause. At 30 minutes, a construction truck parks at the side of the street (E3). It carries no device and sends no report, and the network learns of it only when the links behind it start to fail, unless Physical AI senses it first through ISAC.

\textbf{Performance Measure:} Our comparison focuses on handover, which moves a vehicle from its serving cell to a neighboring cell. All three AI paradigms hand vehicles over through the same 3GPP procedure~\cite{3gpp38331}, and they differ in when and where they move each vehicle and how they adjust cells. A vehicle is in outage at a given moment if it does not receive its required 200~Mb/s, whether its link is too weak or it is being handed over or reconnected. The outage probability is the fraction of time that vehicles spend in outage, checked every 50~ms over all vehicles. An outage probability of 4\%, for example, means a vehicle lacks its required rate for about 2.4 seconds in every minute of driving. During this time, a vehicle at 47~km/h travels more than 30~m without the sensor data of the vehicles around it.

\textbf{Three AI Paradigms:} We compare three controllers, each built on top of the previous one, which differ mainly in what they know.
\begin{itemize}
\item \textit{Conventional AI} is an LSTM neural network that decides when to hand a vehicle over. Its inputs are the three standard measurements that cellular networks already use for handover decisions, namely the reference signal received power (RSRP), which gives the strength of a cell's signal, the reference signal received quality (RSRQ), which relates that strength to the total received power, and the signal-to-interference-plus-noise ratio (SINR). The LSTM takes these measurements for the serving cell and the three neighboring cells over the last 1.5~s and decides whether the vehicle should move to the strongest neighboring cell.
\item \textit{Agentic AI} adds an agent on top of this LSTM, which combines Generative and Agentic AI. For the generative part, we use Qwen2.5-1.5B-Instruct, a small open LLM that can run at the network edge. We fine-tune it with low-rank adaptation (LoRA), which trains only a small set of added weights, to choose the action that suits each situation in our network. Every few seconds, it calls tools that return the KPIs of each cell, the record of recent configuration changes, its own past actions, and the road segments where a cell often fails. It can then raise the transmit power of a cell, steer vehicles away from it, roll back the last configuration change, or hand vehicles over early in a failure spot, and it reverts any action that does not help.
\item \textit{Physical AI} keeps the same agent and adds physical constraints and control links on both timescales. On the slow timescale, its tool returns what Agentic AI lacks, namely vehicle routes, the positions of buses and trucks, obstacles sensed through ISAC, and the location of a new interferer, which tells the agent whether a failure has a physical cause, and it predicts the outage of each candidate action before the agent applies it. On the fast timescale, it predicts every link up to 1.5~s ahead and hands a vehicle over before its link fails.
\end{itemize}

\textbf{Training and Evaluation:} The LSTM and the LLM are trained offline, before testing. First, the LSTM of Conventional AI learns from four 20-minute training runs of normal traffic without events, labeled with the handovers that would have avoided outage, and its decision threshold is set on three further validation runs. Second, the agent's LLM learns from 20 runs of 40 minutes, two of them for validation, with the three events at random cells and times. At each decision point, a short checklist, shown in Table~\ref{tab:settings}, picks the correct action, and these examples fine-tune the LLM on one graphics processing unit (GPU). This checklist only creates training examples, and all results come from 8 further test runs, which neither model sees.

\subsection{Analysis}

Fig.~\ref{fig:outage} shows how outage evolves as the three events accumulate. Over 40 minutes, Conventional AI leaves a vehicle in outage 6.5\% of the time, Agentic AI 2.1\%, and Physical AI 1.3\%. For a driver, this means losing the required rate for about 3.9~s in every minute with Conventional AI, but for less than 1~s with Physical AI. Agentic AI lowers outage by 67\% and Physical AI by 80\% compared with Conventional AI, and Physical AI remains 39\% below Agentic AI.

In normal traffic, the three paradigms perform alike at about 1.4\%. The LSTM already handles the turns and passing buses of daily traffic, and the agent rightly finds nothing to fix. Physical AI adds little until the physical world changes in ways that training did not cover.

An unplanned transmitter, as in E1, is exactly such a change, and it more than quadruples the outage of Conventional AI to 6.5\%. This happens as its LSTM learned only normal traffic without accounting for interference and has no loop to adapt to it. On the other hand, Agentic AI notices the interference only once links start to fail, and its outage first rises to about 3.8\%. It then adapts step by step, adjusting the interfered cell and handing vehicles over early in the failing spots, which gradually brings its outage down to 2.1\%. This delay
illustrates the limit identified in Section~\ref{sec:II}, as network data alone reveals a physical change only through the failures it causes. Physical AI peaks at only 1.7\% and ends the phase 43\% below Agentic AI. Its layer locates the interferer within seconds from what several cells measure and predicts the effect of each candidate action before the agent applies it.

A faulty software update, as in E2, is a routine risk in live networks and a fault that only reasoning can resolve. Vehicle reports still look normal, and Conventional AI keeps serving through the weakened beams, climbing to about 9\% before settling at 8.2\%. Agentic AI finds the recent change in the record of configuration changes and undoes it, which lowers its outage from a peak of about 4\% to 1.9\%, while Physical AI, which uses the same agent but enters this phase with lower outage from E1, remains lowest at 1.1\%. This event shows why agents already run in live networks, and Physical AI keeps this benefit of the agent.

The construction truck in E3 is the parked truck of step~(1), an object that sends no report. Vehicles behind it lose their links to cell~1, and Conventional AI peaks at about 11.5\% and settles at 10.0\%. Agentic AI rises briefly to 2.4\% and settles at 2.2\%, as it hands vehicles over early where failures cluster, but it finds these spots only after the first failures appear in the data. On the other hand, Physical AI senses the truck as soon as it parks and hands the following vehicles over before they reach its shadow, rising only to 1.3\% and staying lowest.

Taken together, Conventional AI handles the routine dynamics it was trained on, Agentic AI resolves faults that network data reveals, and Physical AI anticipates changes that only the physical environment reveals.

\subsection{Complexity and Trade-Offs}

In AI-native networks, each AI paradigm trades speed, accuracy, and overhead differently, and none comes without cost. Conventional AI is fast but becomes inaccurate in new conditions, Agentic AI adapts to new goals but its reasoning takes seconds and starts only after a failure, and Physical AI anticipates changes but needs sensing and
reports from physical bodies. The proposed framework balances this trade-off by design, as the two timescales keep the agent away from urgent actions and every decision is planned for the moment it takes effect. Our case study reflects this balance, in which the LSTM decides in under a millisecond, the LLM answers within its 2~s decision delay, and Physical AI updates its expectation of every link 20 times per second. This anticipation has a price, as Physical AI needs vehicle reports and ISAC sensing, which Conventional and Agentic AI do not use. ISAC and constant monitoring of every link add complexity and energy use at each base station and edge site.

\section{Conclusions and Future Research Directions}
\label{sec:V}

This article traced the evolution of AI in wireless networks from Conventional AI to Generative, Agentic, and Physical AI, with each paradigm building on the previous one. We proposed a framework that adds Physical AI as a closed-loop layer alongside Conventional and Agentic AI. In a dense urban case study, Agentic AI lowered outage by fixing problems visible in network data, while Physical AI lowered it further by anticipating physical changes, which shows that physical awareness allows future networks to act before service degrades.

Future studies should make Physical AI energy efficient, for instance through an energy agent that uses ISAC only when needed and weighs the gain of each action against its energy. The whole framework must also become immune to adversarial attacks, such as falsified device reports, spoofed sensing signals, or inputs crafted to mislead the agent. Each layer could verify device reports against network measurements and use the action bounds as a safety check against manipulated decisions.

\bibliographystyle{IEEEtran}
\bibliography{Ref}

\end{document}